\documentclass[12pt]{article}
\usepackage{amssymb,amsmath,esint,titlesec,mathrsfs}
\titleformat*{\section}{\normalsize\bf}
\titleformat*{\subsection}{\small\bf}

\begin{document}


\begin{titlepage}

\setlength{\baselineskip}{18pt}

                               \vspace*{0mm}

                             \begin{center}

{\Large\bf Harmonicity and the geodesic rule for topological defects}

                                   \vspace{40mm}

              {\large\sc  Nikolaos \  Kalogeropoulos} $^\dagger$\\

                            \vspace{3mm}

  \normalsize\emph{Department of Mathematics,\\
                              German University in Cairo,\\   
                             New Cairo, Egypt.}\\ 
                            \vspace{2mm}
                         
                                    \end{center}

                            \vspace{20mm}

                     \centerline{\large\bf Abstract}
                     
                           \vspace{3mm}
                     
\normalsize\rm\setlength{\baselineskip}{18pt} 

\noindent\rm We consider topological defects resulting from the bubble collisions and their subsequent slow mixing
in quasi-equilibrium  first-order phase transitions proceeding by bubble nucleation. 
We analyze field theories undegoing global symmetry breaking.  
We point out that the validity of the geodesic rule follows from the harmonicity of the field equations 
and its equivalent mean value property. We argue about the validity of the 
geodesic rule for global defects in  finite temperature field theory by using  optimal transportation.  
We comment on the the challenges  arising in formulating and establishing a similar rule for defects formed from 
local/gauge ``symmetry breaking".

                       \vfill

                                                                         
                             \vfill

\noindent\rule{10cm}{0.3mm}\\  
   \noindent   $^\dagger$ {\normalsize\rm Electronic mail: \   {\sf nikos.physikos@gmail.com}}
\end{titlepage}
 

                                                                                \newpage                 

\rm\normalsize
\setlength{\baselineskip}{18pt}

\section{Introduction} 
The formation and evoluton of topological defects \cite{VS} is one of the outstanding problems  in classical and thermal field theories \cite{Thermal1, Thermal2}.
Even though the existence of static topological defects seems to rely on well-established homotopic arguments \cite{Mermin, Michel, PT}, 
many of their aspects are not yet fully understood.  
One of such aspects is how these topological defects are formed. For the case of defects arising from global symmetry breaking, 
in continuous phase transitions, the Kibble-Zurek mechanism \cite{Kibble1, Kibble2, Zurek1, Zurek2, DCZurek}
provides a description which seems to be supported by  the experimental data 
and numerical simulations which have been performed so far. 
For the case of first-order phase transitions though \cite{HBD, Fer, SZ}, or for the case of defects arising from local/gauge ``symmetry breaking", 
the  situation is less clear. In the latter case it is also questionable, since the earliest days of these investigations,  
whether the geodesic rule and its results which have been successful to the case of global defects are valid \cite{RS, CS, PV}.\\

The geodesic rule states that during the formation of a topological defect the order parameter follows in the vacuum manifold the ``shortest path"/geodesic 
between the values that the order  parameter has in two regions which were initally causally disconnected, when these two regions interact to form the 
topological defect. This ``geodesic rule"  relies on energy minimization and has also been proposed to rely on the stochastic nature of the interaction 
of the two afore-mentioned interacting regions \cite{NK1, NK2, NK3}.  \\

We examine the validity of the geodesic rule in the formation of topological defects in first-order quasi-equilibrium phase transitions proceeding 
by bubble nucleation, from an analytical viewpoint.
In Section 2, we argue that  the underlying reason why the geodesic rule works for defects arising from global symmetry breaking 
is that the equation govering the  behavior of the order parameter, in a quasi-static approximation, is harmonic. 
We work with first order phase transitions proceeding by bubble nucleation and subsequent collisions 
and we assume near thermal equilibrium and quasi-static processes throughout this work. 
The harmonicity of the order parameter is equivalent to the mean value property 
that the order parameter has in the colliding bubbles. This induces the convexity of the effective path interpolarting between the order parameters 
of these two bubbles, which gives rise to the geodesic rule. In Section 3 we extend this idea to thermal field theories through optimal transportation. 
In Section 4 we  present the challenges and provide a suggestion for some of their resolutons to the case of local/gauge defects. 
Section 5 presents some conclusions and a discussion related to future work. \\


\section{Harmonicity and the mean value property}      
                
 Consider a simple zero-temperature, classical field theory, involving only scalar fields \ $\phi : \mathcal{M} \rightarrow  \mathbb{M}$. \ 
The classical action has the  form 
\begin{equation}    
                          \mathcal{S}[\phi] \ = \ \int_{\mathcal{M}} \left\{ (\partial_\mu \phi)(\partial^\mu \phi) + V(\phi) \right\} \mathrm{dVol}_\mathcal{M}                      
\end{equation}
where \ $\mathcal{M}$ \ stands for the underlying 4-dimensional Minkowski spacetime, \ $\mathrm{dVol}_\mathcal{M}$ \ is its corresponding volume element  and \ 
$\mu= 0, \ldots, 3$. \ The target space \ $\mathbb{M}$ \ 
is usually assumed to be some compact space with the standard open-set metric topology, which usually has some group theoretical origin being 
the underlying manifold of a Lie group \ $\mathbb{G}$ \ or of a homogeneous space \ $\mathbb{G}/\mathbb{H}$ \ related to it \cite{Mermin, Michel, OR}.  
We assume that \ $\mathbb{M}$ \ is endowed with a Riemannian metric \ $\mathbf{g}$. \ 
As mentioned above, \ $\mathbb{M}$ \ is usually taken to be the result of symmetry 
breaking \ $\mathbb{G} \rightarrow \mathbb{G}/\mathbb{H}$, \ where \ $\mathbb{H}$ \ indicates the isotropy (unbroken) subgroup of \ $\mathbb{G}$. \   
This is global symmetry breaking pattern arises due to the particular form of the potential \ $V(\phi)$ \ whose precise form is not relevant for this work.
The metric \ $\mathbf{g}$ \ on \ $\mathbb{M}$ \  is dictated by the physical requirements of the system, but when feasible, it is taken to be bi-invariant under 
the group action of \ $\mathbb{G}$ \ on \ $\mathbb{M}$. \\     

For  (1), the vacuum  is attained when \ $V(\phi)=0$. \ We have tacitly assumed that \ $V(\phi)$ \  is bounded from below, 
and we have set this lower bound to zero.  Then, only the kinetic term is non-zero and the action on the vacuum becomes  
\begin{equation}
             \mathcal{S}_{\mathbb{M}}[\phi] = \int_{\mathcal{M}} \left\{ (\partial_\mu \phi)(\partial^\mu \phi) \right\}  \mathrm{dVol}_\mathcal{M}
\end{equation}

Let us begin with the case in which \ $\mathbb{M} = U(1)$. \ The same argument applies when \ $\mathbb{M} = \mathbb{R}^n$.  \ 
Bieberbach's theorem states that every compact, connected, flat manifold without boundary has a finite cover by a flat torus and its fundamental 
group is a torson-free crystallographic group \cite{Charlap}.  In the case of non-compact \ $\mathbb{M}$,  \  in our case if \ $\mathbb{M} = \mathbb{R}^n$, \ 
one has to either compactify \ $\mathbb{M},$ \ or allow only functions which have compact support on 
\ $\mathbb{M},$ \ or restrict only to  functions which have appropriate asymptotic behavior at spatial infinity,
 so all physically relevant quantites remain finite. The latter are delicate analytic issues related to the functional spaces one uses in solving the 
field equations. We  will not delve any further in this work in such analytical issues since they are not of any importance for what follows.   \\

Imposing the stationary action condition to small variations of \ $\phi$ \ and ignoring the contributions due to the boundary/asymptotic terms gives 
rise to the field equation for  $\phi$  which is 
 \begin{equation}  
              \partial^\mu\partial_\mu \phi = 0
 \end{equation} 
In the case of static or quasi-static configurations, one can ignore the temporal variations of \ $\phi$ \ and 
get, assuming the signature \ $(-+++)$ \ of the Minkowski metric of \ $\mathcal{M}$     
 \begin{equation}
                      \partial^i\partial_i \phi = 0
  \end{equation}
where \ $i=1,2,3$ \ are the spatial components of the Minkowski metric of \ $\mathcal{M}$. \ We have essentially restricted our attention to a
space-like hypersurface \ $\Sigma \subset \mathcal{M}$ \ for which the zeroth component of the metric (time) is fixed. Such \ 
$\Sigma$ \ gets an induced Euclidean metric from the one of \ $\mathcal{M}$. \ As a result, (4)  is Laplace's equation on \ $\Sigma$. \ The  solutions of (4) 
are static fields \ $\phi$, \ each component of which is a harmonic function \ $\phi^a : \Sigma \rightarrow \mathbb{R}, \ 
a = 1,\ldots, \mathrm{dim}\mathbb{M}$. \   Since the components \ $\phi^a$ \ of \ $\phi$ \  are decoupled in (4), we can treat \ $\phi$ \ itself as 
a harmonic function through each component separately, as long as we remain within the current approximation. \\  

In the case that the target space \ $\mathbb{M}$ \ is not flat, but has a Riemannian metric \ 
$\mathbf{g}$ \ with components in some basis \ $g_{ab}$ \ then the deceptively simple action (1) can be written in greater detail as 
\begin{equation}
                           \mathcal{S}_\mathbb{M} [\phi] \ = \ \int_\mathcal{M} \left\{  (\partial_\mu \phi^a)(\partial^\mu \phi^b) g_{ab}  \right\} \mathrm{dVol}_\mathcal{M}
\end{equation}
As for the case of flat manifolds, if one restricts attention to static or quasi-static fields \ $\phi$, \ one reduces the behavior to 
fields defined on the hypersurface \ $\Sigma$ \ instead of \ $\mathcal{M}$. \  Then if one uses the first variation of the action (5) on the
vacuum manifold \ $\mathbb{M}$, \ the corresponding equations for the components \ 
$\phi^a, \ a=1, \ldots, \mathrm{dim}\mathbb{M}$ \ of the field \ $\phi$ \ satisfy  
\begin{equation}  
                                         \partial^i\partial_i \phi^a + \Gamma^a_{\hspace{1mm} bc} (\partial_i \phi^b)(\partial^i \phi^c) = 0
\end{equation} 
which is the equation defining the harmonic map \ $\phi : \Sigma \rightarrow \mathbb{M}$. \ There is a rather elaborate theory of harmonic 
maps between Riemannian manifolds, especially for the case where the Ricci curvature of the target space \ $\mathbb{M}$ \ is non-positive \cite{Jost}.
However, we will not need in this work any of its results, one reason being that  in our cases most of \ $(\mathbb{M}, \mathbf{g})$ \ of interest 
have non-negative Ricci curvature, as we now argue about. \\

  Indeed, a compact Lie group \ $(\mathbb{G}, \mathbf{g})$ \ endowed with a bi-invarant metric 
\ $\mathbf{g}$ \ has non-negative sectional curvature \ $K_e(X,Y)$ \  at its unit element \ $e$ \ given by
\begin{equation}     
               K_e(X,Y) =   \mathbf{g}(R(X,Y)Y, X) = \frac{1}{4}  \lVert [X,Y] \rVert ^2 \geq 0
\end{equation} 
for all \ $X, Y \in T_e \mathbb{G}$ \ where \ $T_e\mathbb{G}$ \ is the Lie algebra of \ $\mathbb{G}$ \ \cite{Jost, Hel}.   Because the Riemannian metric 
\ $\mathbf{g}$ \  is bi-invariant on \ $\mathbb{G}$, \ this inequality holds  for all points of \ $\mathbb{G}$. \ Since \ $K_e(X,Y) \geq 0,$ \  so is the Ricci curvature 
for all points/elements of \ $\mathbb{G}$. \ In classical field theories, we usually  assume, mainly for simplicity, that \ $\mathbb{G}$ \ is a simple Lie group. 
Then one can see that the sectional curvature at every point of \ $\mathbb{G}$ \  is strictly positive, and not just non-negative, and so is the Ricci curvature
of the vacuum manifold \ $\mathbb{M} = \mathbb{G}$.  \\

In the case that \ $\mathbb{M}$ \ is  the homogeneous space of a compact Lie group \ $\mathbb{G}$, \ namely if \ $\mathbb{H}$ \ 
is a closed subgroup of \ $\mathbb{G}$ \ such that \ $\mathbb{M} = \mathbb{G}/\mathbb{H}$  \ is equipped with the quotient metric,  
\ the map \ $\pi: \mathbb{G} \rightarrow \mathbb{M}$ \ is a Riemannian submersion \cite{ON}. 
Let \ $P\in \mathbb{G}, \ Q \in \mathbb{M}$ \ and \ $\pi (P) = Q$. \ 
One defines the vertical space 
\begin{equation}
       \mathcal{V}_P = \mathrm{ker} (d\pi_P) =  T_P (\pi^{-1}(Q))
\end{equation}
and its orthogonal complement in \ $\mathbb{G}$ \ with respect to \ $\mathbf{g}$ \ by
\begin{equation}
        \mathcal{H}_P = (\mathcal{V}_P)^\perp   
\end{equation}
as the horizontal space at \ $P$. \ If \ $Z,W \in \mathcal{H}_P$ \ are horizontal vectors at \ $P \in \mathbb{G}$ \ 
and \ $\widetilde{Z} = d\pi (Z), \widetilde{W}= d\pi (W) \in T_Q \mathbb{M}$, \ then O'Neill's formula \cite{ON} gives that 
\begin{equation}
              K_\mathbb{M} (\widetilde{Z}, \widetilde{W}) = K_\mathbb{G} (Z,W)  + \frac{3}{4} \|  [Z,W]^\mathcal{V} \|  
\end{equation} 
where \ $[Z,W]^\mathcal{V}$ \ is the vertical component of the vector \ $[Z,W]\in T_P\mathbb{G}$. \  As a result of  (10), Riemannian 
submersions do not decrease  the sectional curvature at any  point, hence they also do not decrease the Ricci curvature. 
So the homogeneous space \ $\mathbb{M}$ \ has also non-negative Ricci curvature at every point. \\  

Even in view of the above geometric arguments, the main reason for not using harmonic maps  to check the validity 
geodesic rule has to do with the underlying dynamical behavior of the system undergoing this first order  phase transition
which proceeds by bubble nucleation. 
The details of such a nucleation process are largely unknown 
in most cases despite substantial work on this matter going back at least  six decades \cite{Lan, Col, CC}. 
What is even less well understood is the  exact way in which these bubbles expand before they collide \cite{Thermal1, Thermal2, Kal}. 
Even if we assume that the process of expansion of these 
bubbles which contain the true vacuum \ $\mathbb{M}=\mathbb{G}/\mathbb{H}$ \ inside  the ``sea" of the metastable vacuum \ 
$\mathbb{G}$ \  proceeds slowly, so a quasi-static action without temporal components is still valid, 
the rate of increase of such bubbles as well as their relative size upon collision may be enough to potentially invalidate 
any purely geometric arguments relying exclusively on matching between harmonic maps in each of these bubbles. 
The issue becomes more severe if one also assumes that  such a first-order phase transition takes place inside an environment 
of non-zero ambient temperature. Such an  environment  is assumed to have any pertinent features 
such as the temperature slowly varying in time,  in order to still be able to apply statistical mechanical and thermodynamic 
concepts in this analysis.\\

Consider two bubbles which are initally causally disconnected in \ $\mathcal{M}$. \ Then they expand slowly, their boundaries approach 
each other and eventually collide to start forming a global topological defect. 
More than two such bubbles each having a different value of the order parameter \ $\phi\in\mathbb{M}$ \ will have to collide 
to form a topological defect such as  a topological string or a monopole.  
We assume that such bubbles collide in pairs rather than in threes or fours at the same time, 
the latter being extremely unlikely especially near the start of the phase transition when few bubbles of the true vacuum are present 
and they are relatively small so they do not occupy a substantial part of the volume of the spacetime \ $\mathcal{M}$. \\
  
Getting back to the quasi-static approximation, each of these bubbles has a spatial extent, a volume,  as measured by a positive-definite  
Euclidean metric induced on space-like hypersurface \ $\Sigma$ \ of space-time \ $\mathcal{M}$. \  If a bubble has a radius 
\ $R$ \ at some moment, then the classical action involves maps \ $\phi$ \ whose domain is a ball of radius \ $R $ \ centered at some 
point of \ $x\in\Sigma$.  \ Let us indicate such a ball by \ $B_R(x)$. \  The range of this map \ $\phi$ \ is a particular point 
of the true vacuum manifold \ $\mathbb{M}$. \ This happens because when a bubble is nucleated, then \ $\phi$ \ randomly acquires 
 one particular value in the vacuum manifold \ $\mathbb{M}$. \ 
After the bubble starts expanding in space,  the value of the field \ $\phi$ \  in it 
remains uniform. The value of \ $\phi$ \ in any one bubble has no reason to change, as the action of the  system 
has already attained its minimum energy by transitioning from the meta-stable \ $\mathbb{G}$ \ to the true vacuum \ $\mathbb{M}$. \ 
In effect therefore, when we use this approach, we focus on the value of the vacuum inside an individual bubble, which is a point 
\ $P$ \ in \ $\mathbb{M}$. \ So the analysis of what happens to \ $\phi$ \  
is purely taking place in or around \ $P\in \mathbb{M}$ \ for each bubble.\\
 
In geometric terms, we are actually considering the behavior of the field \ $\phi$ \ only  at \ $P\in\mathbb{M}$, \ and the tangent space \  $T_P\mathbb{M}$ \ 
or more generally the space of jets  for each point \ $P$.\  In working with individual bubbles, we do not really consider what is happening 
inside the full vacuum manifold \ $\mathbb{M}$. \ 
To simplify things and keep only the lowest order derivatives, let us deal only with tangent spaces rather than jet spaces at \ $P$ \ in general.   
Each of these tangent spaces \ $T_P\mathbb{M}$ \ is diffeomorphic 
to  \ $\mathbb{R}^n, \  n = 1,\ldots, \mathrm{dim}\mathbb{M}$. \ Each tangent space is also locally isometric to the Euclidean 
space of the same dimension.  This is trivially true for any Riemannian manifold and can be explictly seen by the existence of 
Riemann normal coordinates around every point of \ $\mathbb{M}$. \ So,  we simplify  the problem from finding harmonic maps
from bubbles to \ $\mathbb{M}$ \ to finding harmonic maps from bubbles to \ $T_P\mathbb{M}$ \ which is a Euclidean space. 
In essence, through this approximation, we have simplified the search for \ $\phi$ \ from harmonic maps from the bubbles 
to \ $\mathbb{M}$ \ to the search for harmonic functions from each bubble to \ $\mathbb{R}$, \ 
each such function substituting for the local component of the harmonic map to \ $\mathbb{R}^n$. \\                                          

Consider now a function \ $f$ \ on this \ $\mathbb{R}^n$,  \ $f: \mathbb{R}^n \rightarrow \mathbb{R}$ \ which is of class at least \ $C^2$ \ 
(twice continuously differentiable). Let \ $P\in\mathbb{R}^n$. \ Then \ $f$ \ is harmonic on each bubble  if and only if it obeys the mean value property, 
namely if its average value over any sphere \ $S_R(P)$ \  of any radius \ $R$ \ centered at \ $P$ \ is equal to the value of the 
function at \ $P$ \ \cite{ABR}.  Symbolically       
\begin{equation}
                         f(P) = \frac{1}{\mathrm{Vol}(S_R(P))} \int_{S_R(P)} f  \ dS
\end{equation}
where \ $dS$ \ stands for the infinitesimal surface element (measure) of \ $S_R(P)$ \  and \ $\mathrm{Vol}(S_R(P))$ \ is the 
volume/Lebesgue measure of that sphere.
By seeing a ball as made of concentric spheres, the mean value property of harmonic functions is also valid for balls of any 
radius \ $R$ \  in \ $\mathbb{R}^n$. 
Due to  the harmonic property, the value of \ $\phi$ \ inside each bubble has to be constant, something which had appeared just as a reasonable 
assumption in the previous paragraph.\\
   
Consider now two bubbles which collide in order  to start forming a topological defect. Assume that the value of the scalar field 
\ $\phi$ \ in each of these two bubbles is independent of the other, an assumption which is valid since initially the bubbles were causally 
disconnected upon their nucleation. For this to be valid we also assume that the bubbles were nucleated at roughly the same time after 
the beginning of the phase transition. When the bubble boundaries approach each other and collide, the bubbles have approximately 
the same size, each having a radius roughly \ $R$. \\
  
Let the volume of each bubble be indicated by \ ${\mathrm{Vol} (B_{R_1}), \mathrm{Vol} (B_{R_2}).}$ \  
Since the map \ $\phi$ \ has components each of which behaves locally in the true vacuum \ $\mathbb{M}$ \ like a  harmonic function, 
around the point \ $P$ \ where the two bubble boundaries start touching each other, \ $\phi$ \ 
will have coordinate components which will still have to obey the mean value property. Let the values of \ $\phi$ \ be \ $\phi_1$ \ and \ $\phi_2$ \ 
in each of the two colliding bubbles. Consider an imaginary ball around this ``collision point" 
\ $P$ \ whose radius \ $R_0$ \ satisfies \ $R_0 \leq R_i, \  i= 1, 2$. \ Then according to the mean value property for balls, 
the center \ $P$ \ of this ball\ $\mathrm{B}_{R_0}(P)$ \  will have an effective value of \ $\phi$ \ which is given by the mean value           
\begin{equation}
     \phi_{\mathrm{eff}} = \frac{\phi_1 \mathrm{Vol}_0(R_1) + \phi_2 \mathrm{Vol}_0(R_2)}{\mathrm{Vol}_0(R_1) + \mathrm{Vol}_0(R_2)}
\end{equation}
where \ $\mathrm{Vol}_0(R_i) = \mathrm{Vol} (B_{R_i}) \cap \mathrm{Vol}B_{R_0}(P), \ i=1,2$. \  This equation was given in \cite{NK1}  without further justification as being 
``reasonable". Here  it is derived from the mean value property for harmonic functions. \\

There is an obvious objection to (12) in that \ $\phi_{\mathrm{eff}}$ \ may not be a point of \ $\mathbb{M}$. \ 
This objection would be  correct. By simplifying (6) and working with harmonic 
functions instead of harmonic maps on \ $\mathbb{M}$, \ we are essentially working not with \ $\mathbb{M}$ \ but with a polyhedral approximation of it.  
Let us call this polyhedral approximation as \ $\mathbb{M}_{\mathrm pol}$. \ 
This is an allowed approximation as  any smooth Riemannian manifold such as \ $\mathbb{M}$ \ can be adequately approximated, in  bi-Lipschitz or  
Gromov-Hausdorff sense, by a Euclidean polyhedral space \cite{Bowditch} due essentially to a theorem of  Whitehead.  
To be more specific, one can embed isometically any Riemannian manifold into some high dimensional 
Euclidean space \ $\mathbb{R}^N$ \  by the Nash embedding theorem \cite{Nash}. 
Consider then a triangulation of \ $\mathbb{M}$ \ and substitute each of its simplices 
by a flat Euclidean simplex  in \ $\mathbb{R}^N$ \ whose vertices are the points of the simplex of \ $\mathbb{M}$.  \ As the length of the sides of the
triangulation go to zero, the resulting Euclidean spaces converge in a bi-Lipschitz, and therefore in a Gromov-Hausdorff sense, to \ $\mathbb{M}$. \ 
Since we are only interested in line segments of the polyhedral approximation, without any additional curvature assumptions on the metrics, 
the above approximation is sufficient for our purposes. \\

We use bi-Lipschitz and Gromov-Hausdorff convergence related to polyhedral approximations 
of the  compact space \ $\mathbb{M}$ \  in order to have a flexible enough approximation scheme to find limits 
in the case of thermal field theories too. We find it hard to justify, and essentially going against the economy of a theoretical 
approach unless there are reasons to do the opposite, to change an approximation or convergence scheme from zero 
to non-zero temperature field theories in what follows.\\ 

Consider now two colliding balls of roughly the same size, since as we have assumed they were produced by nucleation at roughly 
the same time. Then, in the afore-mentioned polyhedral approximation \ $\phi_{\mathrm{eff}}$ \ 
will be the midpoint or a point near it, of the line segment joining \ $\phi_1$ \ and \ $\phi_2$. \ However, the argument leading to condition (12) 
is valid for any relative size of the two colliding bubbles. As a result (12) can also be genralized to be the convexity property                      
\begin{equation}
                        \phi_{\mathrm{eff}} = t \phi_1 + (1-t) \phi_2 
\end{equation}
with
\begin{equation}
 t = \frac{\mathrm{Vol}_0(R_1)}{\mathrm{Vol}_0(R_1) + \mathrm{Vol}_0(R_2)} 
\end{equation}
with \ $0\leq t \leq 1$. \ In other words \ $\phi_\mathrm{eff}$ \ belongs to a line segment of the polyhedral approximation \ $\mathbb{M}_\mathrm{pol}$. \ 
Since this is a line segment, it is a geodesic on \ $\mathbb{M}_\mathrm{pol}$ \  which has Euclidean metric. 
Due to the fact  that \ $\mathbb{M}_\mathrm{pol}$ \ converges in a bi-Lipschitz sense to \ $\mathbb{M}$ \ as the length of the sides of the triangulation decreases, 
according to the Arzel\'{a}-Ascoli theorem there is a subsequence of the decreasing triangulations which converges uniformly to a curve of \ $\mathbb{M}$. \ 
But the bi-Lipschitz convergence guarantees that in the limit the bi-Lipschitz constant becomes one, 
therefore in the limit, the resulting curve on \ $\mathbb{M}$ \  is a length minimizing curve, 
which is a geodesic on \ $\mathbb{M}$. \ This establishes, under the above stated assumptions, the validity of the geodesic rule.\\

At this point one should be careful about the terminology. We use the word ``geodesic" to mean a locally length minimizing curve. 
In a Riemannian manifold, such as \ $\mathbb{M}$, \ there is always a geodesically convex neighborhood around any point \cite{Jost}. 
Within this neighborhood the above argument holds. However on the cut-locus and outside it, a geodesic may be length maximizing, 
or it may just be  a stationary point of the length functional in a variational treatment, and there may be more than one geodesic joining two points.  
Our argument does not cover such cases. We understand that by ``geodesic rule" in the theory of defect formation
we imply that  ``geodesics" only mean ``curves of minimal length". This following the terminology of Metric Geometry  rather than that of 
Riemannian Geometry which also covers more the general cases stated above.\\                    


\section{The case of thermal field theories}

Suppose  that we have this system undergoing a first order phase transition by bubble nucleation which  is in a thermal environment of temperature \ $T$. \ 
Our  assumptions are still in effect, that the phase transition proceeds very slowly, so the quasi-equilibrium conditions hold at every instant, 
and that one can use conventional Statistical Mechanics following Boltzmann and/or Gibbs to describe this phenomenon, especially the 
terminology, the formalism and the equivalence of the classical equilibrium ensembles. None of these assumptions are trivial or obvious for a themal system,
and their strict application to any system needs a stronger theoretical basis than the one currently available, in the author's opinion.  Still, we work within these
assumptions and as a by-product, we get the validity of conventional Thermodynamics.  \\

In a themal environment, the corresponding classical thermal field theory's behavior is encoded through the canonical ensemble, where the partition function is  
\begin{equation}   
           \mathcal{Z} = \int [d\phi] e^{-S[\phi]}
\end{equation}
In this functional integral the time variable \ $x^0 = t$ \ of \ $\mathcal{M}$ \ has been ``Wick-rotated" to the complex axis \ $\tau = it$ \ which has resulted in 
a spacetime of signature \ $(++++)$. \ Moreover, the time direction is compactified to a circle of length \ $1/T$ \ where \ $T$ \ stands for the temperature, 
and \ $\phi$ \ is assumed to have periodic boundary conditions in this direction
\begin{equation}
     \phi (\tau = 0, x^i) =  \phi (\tau = 1/T, x^i) , \ \ \ i=1,2,3
\end{equation}
So, the action (2), (5) becomes, on the vacuum manifold
\begin{equation}
       \mathcal{S}[\phi] = \int_0^{1/T} d\tau \  \int \left\{(\partial_\mu \phi)(\partial^\mu \phi) \right\} \mathrm{dvol}_{\Sigma} 
\end{equation}
The observation at this point is that there is no guarantee that the vacuum manifold at temperature \ $T$ \ is the same as at temperature \
$T=0$, \ which was \ $\mathbb{M}$. \ Actually, it is well-undertood that the vacuum manifold at some tempearture \ $T$, \ let us call it 
$\mathbb{M}_T$ \ is different from \ $\mathbb{M}$ \ since the thermal contributions to (15) modify the classical potential \ 
$V(\phi)$, \ to some effective potential \ $V_\mathrm{eff}(\phi)$ \ \cite{CW}.\\

 It is somewhat known what are the relations between the minima of
\ $V(\phi)$ \ and \ $V_\mathrm{eff}(\phi)$ \ \cite{Thermal1, Thermal2, CW}  and what are their implications for phase transitions, 
although speculations with some initial positive indications exist also  for the case of particle systems with short-range potentials  \cite{Pettini}. 
Since the exact calculation of the partition function (17) is practically intractable, we have to resort to some approximations.
Let us assume that the thermal fluctuations do not contribute substantially in the partition function/path integral (17) 
so they cannot substantially change the classical vacuum \ $\mathbb{M}$. \  
Then we choose to approximate the vacuum \ $\mathbb{M}_T$ \ with Gaussian probability distributions around each point \ $P\in\mathbb{M}$. \
Let us assume that all  such Gaussian distributions have the same standard deviation which we can set equal to unit, 
which is a reasonable assumption due to the homogeneity of \ $\mathbb{M}$.  \\

What we propose  is within the spirit of introducing ``noise"/stochasticity, as in the case of  Langevin versus Fokker-Planck equations, 
in order to deal with a fluctuating background. Underlying this approximation is the separation of time scales, so the field theory variables 
operate at a  far shorter time scale when compared to the far slower varying background. 
The choice of the Gaussian distribution around any point of \ $\mathbb{M}$ \ can be partially justified by the Gaussian form of (17) and partially 
by the wide range of applicability of the Central Limit Theorem for independent identically distributed random variables which are assumed 
to reflect  the collective description of the slowly varying background degrees of freedom.  Essentially there is  a ``widening"/``spreading" , or 
``uncertainty" depending on the viewpoint,  about the exact
value of \ $\phi$ \ in each bubble which encodes the thermal fluctuations of the background, and the corresponding fluctuations in 
establishing in such an environment an exact value of \ $\phi$ \ for each bubble.   \\

The Gaussian distribution of mean value zero and standard deviation  unit on the Euclidean space \ $\mathbb{R}^n$ \ is
\begin{equation}
                  \mathcal{N}(0, 1) = (4\pi t)^{-\frac{n}{2}} \exp \left( - \frac{\| x \|^2}{4t}    \right)
\end{equation}
where \ $t$ \ stands for the evolution/``time" parameter. 
Its generalization on a compact manifold \ $\mathbb{M}$ \ is given through the heat kernel \ $p_t(x,y), \ x,y\in\mathbb{M}$ \  \cite{Grig}  
which is the fundamental solution of the heat/diffusion equation on \  $\mathbb{M}$  \    
\begin{equation}
                 \partial_t u(t,x) = \nabla^2 u(t,x)  
\end{equation}
where \ $u(t,x)\in C^2(\mathbb{R}_+ \times \mathbb{M})$ \ and  \ $\nabla^2$ \ is the Laplace operator which is derived using the metric 
\ $\mathbf{g}$ \ of \ $\mathbb{M}$. \ If the initial condition is \ $u_0(x)$ \ then
\begin{equation}
u(t, x) = \int_\mathbb{M} p_t (x,y) u_0(y) \mathrm{dVol}_\mathbb{M}(y)  
\end{equation}
with 
\begin{equation}
      \lim_{t\rightarrow 0^+} u(t,x) = u_0(x)
\end{equation}

The geodesic rule established above came as the result of  the convex interpolation (13), (14) which in turn resulted from the mean value 
property of harmonic functions. In the case of having a (Gaussian) probability distribution around each point of \ $\mathbb{M}$ \ 
expressing the effect of the thermal fluctuations, the corresponding minimization is that of transporting with the least possible quadratic 
``cost", which is proportional to the distance between any two points of \ $\mathbb{M}$, \  the corresponding Gaussians. In essence, we do have 
to solve an optimal transportation problem \cite{Vil} with quadratic cost proportional to the square of the 
geodesic distance \ $d(x,y)$ \ between the support neiborhoods of these two otherwise identical distributions. \\

The Monge formulation of this problem goes as follows: Let \ $\mu, \nu$ \ be the two probability, Gaussian in our case, distributions whose 
transportation ``cost" should be minimized. Let \ $\mu,  \nu$ \ be centered around  \ $x, y \in \mathbb{M}$. \ The total transportation ``cost"/action
is given by 
\begin{equation}
   \mathfrak{S}  = \frac{1}{2} \int_\mathbb{M}  d^2(x, T(x)) \ d\mu (x)           
\end{equation}     
where \ $\mathfrak{S}$ \  has to be minimized over all measurable maps \ $T: \mathbb{M} \rightarrow \mathbb{M}$ \ which push forward 
the measure \ $\mu$ \ at \ $x$ \ to the measure \ $\nu$ \ at \ $y$:  
\begin{equation}
             T_{\# } \mu = \nu
\end{equation}
For points \ $x, y \in \mathbb{M}$ \ this would result in obtaining the length of the 
minimal geodesic joining \ $x, y$, \ assuming it is unique. The Kantorovich view, which is more tractable and more flexible,
as it allows for the splitting of the measure \ $\mu$ \ along branching geodesics,
is to minimize  the action 
\begin{equation}   
    \mathfrak{S} = \frac{1}{2} \int_{\mathbb{M}\times\mathbb{M}}  d^2 (x,y) \ d\pi (x,y)
\end{equation}
where \ $\pi $ \ runs over all couplings \ $\Pi (\mu, \nu)$ \ on \ $\mathbb{M}\times\mathbb{M}$ \ whose marginals are \ $\mu, \nu$ \ respectively. 
Equation (22) is equivalent to (24) for the case of Riemannian manifolds. The latter (24) is defined to be 
the square of the \ $L^2$ \ Wasserstein distance \ $W_2^2(\mu, \nu )$ \ between the probability distributions \ $\mu, \nu$ \ 
as long as \ $\mu, \nu$ \ have finite second moments, which is the case for Gaussian distributions.  
According to McCann's generalization of Brenier's theorem \cite{Vil},
there is a unique optimal transportation plan \ $T$ \ (23) minimizing the Monge-Kantorovich action  (22), (24).   This plan  is given by the 
exponential map \ $\exp_x$ \ at \  $x\in \mathbb{M}$ \ as
\begin{equation}
        T(x) = \exp (\nabla \psi (x))
\end{equation}
This is valid \ $\mu -$almost everywhere on \ $\mathbb{M}$. \  The function \ $\psi :\mathbb{M} \rightarrow \mathbb{R}$ \ is $c$-convex, 
where \ $c(x,y) = 1/2 \ d^2(x,y)$ \  in our case.  Given that \ $\mathbb{M}$ \ is assumed to be compact, then \ $\psi$ \ is Lipschitz, 
and therefore differentiable everywhere, according to Rademacher's therem.  In (25), \ $\nabla$ \ is the gradient on \ $\mathbb{M}$.\\

A brief digression, aimed at completeness,  is in order at this point. 
This type of convexity ($c$-convexity) results from  the generalization of the Legendre-Fenchel  transform, called the $c$-transform \cite{Vil}.  
The $c$-transformed, or $c$-conjugate, of  a function\ $f:\mathbb{M} \rightarrow \mathbb{R}$ \ where \ $c(x,y)$ \ is a cost function,
in our case \ $1/2  \  d^2(x,y)$, \ is given by
\begin{equation}    
   f^c(y) = \sup_{x\in \mathbb{M}}  \left( c(x,y) - f(x)   \right)
\end{equation} 
We see that when \ $c(x,y) = xy$ \ in \  $\mathbb{R}^n$ \  we recover the Legendre transform. 
A function \ $f$ \ is \ $c$-convex if \ $(f^c)^c = f$. \\   

Returning to the main argument, since \ $\mathbb{M} = \mathbb{G}/ \mathbb{H}$ \ is a compact homogeneous space, 
one can readily guess the optimal transportation map to be 
\begin{equation}
             T(x) = g x
\end{equation} 
so that the explicit pushforward of \ $\mu$ \ to \ $\nu$ \  is  
\begin{equation}
      (L_g)_\# \mu = \nu
\end{equation}
Here \ $L_g$ \ indicates the left action of \ $\mathbb{G}$ \ on \ $\mathbb{M}$. \   
This is true because of the transitivity of the action of \ $\mathbb{G}$ \ on \ $\mathbb{M}$, \ namely that for any \ $x, y\in \mathbb{M}$ \
there is \ $g\in \mathbb{G}$ \ such that 
\begin{equation}  
         gx = y 
\end{equation}
We observe that the left multiplication \ $L_g: x \mapsto gx$ \  is an isometry of \ $(\mathbb{M}, \mathbf{g})$ \  
and since the Laplace operator commutes with isometries, the heat kernel is invariant under  the left action of \ $\mathbb{G}$ \ on \
$\mathbb{M}$ 
\begin{equation}
      p_t (gx, gy) = p_t(x,y)
\end{equation}
Since \ $g\in\mathbb{G}$ \ can be written as 
\begin{equation}
             g = \exp (X)
\end{equation}
where \ $X$ \ is a member of the Lie algebra of \ $\mathbb{G}$, \  then \ $X$ \ is tangent to the minimal geodesic between \  $x, y \in \mathbb{M}$. 
This is an extension of the geodesic rule for thermal field theories under the rather stringent assumptions stated above. \\

By hindsight this result is not surprising. Lie groups like \ $\mathbb{G}$ \ are parallelizable manifolds, namely they have trivial tangent bundles, 
since a basis of the tangent bundle at any point can be obtrained by a diffeomorphism through the exponential map from a corresponding 
basis at the unit/origin \ $e$ \ of \ $\mathbb{G}$. \ 
On the other hand, homogeneous spaces like \ $\mathbb{M}$ \ are not in general parallelizable. An obvious 
counterexample is the 2-sphere which is the symmetric, therefore homogeneous, space \ $S^2 = SO(3)/SO(2)$. \ This is not parallelizeable due to 
the hairy ball theorem. Equivalently someone can express this lack of parallelizeability by stating that since \ $\mathbb{M}$ \  is compact 
its Euler characteristic would have to be zero if it were parallelizeable, essentially due to the Poincar\'{e}-Hopf theorem \cite{H}. \\

The advantage of the optimal transportation,  is that it does not require such strong topological conditions as 
parallelizability or a zero Euler characteristic on \ $\mathbb{M}$ \ to be valid. \ It is sufficient in the Brenier-McCann theorem, the function \ $\psi$ \  in (25) 
which implements the optimal transportation plan to be 
$c$-cyclically monotone \cite{Vil}, a condition which is already satisfied since \ $\psi$ \ it is already $c$-convex. 
In some sense this is obvious: we assumed that the initial and final probability distributions are Gaussians of the same standard deviation (18).
An obvious cyclic monotone plan would be to transport all points of \ $\mu$ \ along the non-intersecting geodesics of \ $\mathbb{M}$ \ to \ $\nu$. \ 
This is exactly what the left action (28), (31) does, which is therefore the optimal transportation plan as required.  \\


\section{The challenge of local/gauge defect formation}

The question which naturally arises is whether, or to what extent, someone can argue along the above lines about the possible existence of a  ``geodesic rule" 
for  topological defects arising from a local/gauge ``symmetry breaking". 
We recall that  ``symmetry breaking" for gauge groups is a misnomer. A gauge symmetry is not a ``symmetry" in any sense of the word. 
It is just the freedom to re-parametrize a theory. As a result there is no conserved quantity, following N\"{o}ther's theorem for instance, 
related to  a gauge symmetry. Conserved quantities, such as the electric charge, appear because there is  a global symmetry 
associated to such a gauge symmetry, where the fields are re-parametrized by a  constant  function. \\

In general pure gauge theories the kinematics is expressed by a principal fiber bundle over spacetime endowed 
with a connection, a principal fiber bundle whose structure group is the Lie group \ $\mathbb{G}$ \ of  local/gauge transformations. 
Stating that \ $\mathbb{G}$ \ is the set of gauge transformatons is a misnomer though.  
The group of gauge transformations is actually the automorphism group of this bundle 
whose projection on each  spacetime point is trivial, since it only re-parametrizes the ``internal" degrees of freedom. So, the gauge group 
group is actually not \ $\mathbb{G}$ \ but the latter automorphism group of the bundle which is trivial at each spacetime point and 
which, incidentally, an infinite dimensional one \cite{DK}.\\

One can put a Riemannian metric on this principal fiber bundle, therefore get a unique Levi-Civit\'{a} connection, so one can define geodesics,  totally 
geodesic submanifolds etc. as well as curvature invariants as in the case of global defects. None of these geometric features should depend
on the specific parametrization, namely on the particularly chosen gauge, by definition. So the meaning of the geodesic in clear and unambiguous
and totally disjoint from any specific parametrization. In this our view is substantially different  from most of the existing works on this issue.
To define a geodesic no coordinates or gauge are required. To explicity determine a geodesic, however, more ofthen than not, and  in the 
few cases where explicit computations are possible, we use some particular coordinate system and it is in such explicit calculations 
 where one needs to worry about reparametrization/gauge invariance. \\

The challenge, as is usually the case in field theories, therefore for the case of defects in gauge theories,
starts with identifying the vacuum when scalar fields are coupled to gauge fields.
We take things gradually, so  we start with a brief discussion of classical pure Yang-Mills theory first.   
As was mentione before, the classical pure Yang-Mills theory is modeled on a 
principal fiber bundle which has as base manifold the Minkowski space-time \ $\mathcal{M}$, \
typical fiber the Lie group  \ $\mathbb{G}$, \ and transition functions  taking values in \ $\mathbb{G}$. \
Since the Minkowski spacetime is topologically trivial/contractible, all such principal 
bundles are trivial and isomorphic to \ $\mathcal{M} \times \mathbb{G}$. \ Then all the 
transition functions are trivial, namely they are equal to the unit of \ $\mathbb{G}.$ \\ 

The dynamics of the pure Yang-Mills (non-Abelian) action on 4-dimensional Minkowski space \ $\mathcal{M}$ \ is               
 \begin{equation}
      \mathcal{S}_{YM} = -\frac{1}{4g^2}   \int_\mathcal{M} \mathrm{Tr} (F_{\mu\nu}^a F^{\mu\nu a} ) \ \mathrm{dvol}_\mathcal{M}
\end{equation}
Here \  $g$ \ indicates the coupling constant,  \  $\mathrm{Tr}$ \ is the trace (Cartan-Killing form) defined on  the Lie algebra of \ $\mathbb{G}$ \ 
which has generators \  $T^a, \ a=1, \ldots \mathrm{\dim}\mathbb{G}$ \  normalized through 
\begin{equation}
 \mathrm{Tr} (T^aT^b) = \frac{1}{2} \delta^{ab} 
\end{equation}
and with structure constants 
\begin{equation}
   [T^a, T^b] = if^{abc}T^c
\end{equation} 
and the connection is realized through the covariant derivative, which has components
\begin{equation}
  D_\mu = \partial_\mu - igT^aA^a_\mu
\end{equation}
The fundamental field in Yang-Mills theory is the connection, which is locally represented
as the Lie algebra-valued one form \ $A_\mu (x)= A_\mu^a (x) T^a$. \ 
The corresponding field strength/curvature given by, in components, 
\begin{equation}
      F_{\mu\nu}^a (x) = \partial_\mu A_\nu ^a (x) - \partial_\nu A_\mu ^a (x) +g f^{abc} A^b_\mu (x) A^c_\nu (x)   
\end{equation}
We see that this is already a fully interacting theory due to the self coupling of the 
gauge potential (32), (36),
or in the language of QCD ``the gluons carry color charges". This is in sharp contrast to 
the Abelian case (Maxwell theory) where ``the photons do not carry any electric charge". \\
    
It is unclear what the vacuum may be in such a theory or what properties it may have. 
Due to the quadratic, positive-definite, nature of \ $F^a_{\mu\nu}$ \ in (32), 
one can guess that    
\begin{equation}
 F^a_{\mu\nu} (x) = 0
\end{equation} 
corresponds to a vacuum solution. This, by definition, is a flat connection \ $A^a_\mu (x) $ \  
which is equivalent to the zero connection upon reparametrization/``gauge-equivalence" 
on the principal fiber bundle modeling the system
\begin{equation}
  A_\mu (x) = h(x)\partial_\mu h^{-1}(x)
\end{equation}
where \ $h(x): \mathcal{M} \rightarrow \mathbb{G}$ \ represents a gauge transformation and is 
assumed to be sufficiently smooth for our purposes.\\

As a result of the above, in classical pure Yang-Mills theory the vacuum is one point, namely the 
trivial connection. To be a bit more precise, if one allows connections to be parametrized by the 
the set \ $\mathcal{A}$ \ of all ``potentials" \ $A_\mu^a$ \  
which are equivalent by the group  \ $\mathcal{G}$ \ of gauge transformations locally represented by 
sections of the principal fiber bundle  as \ $h: \mathcal{M} \rightarrow \mathbb{G}$ \ through 
\begin{equation} 
   A_\mu^a (x) \rightarrow h(x)  A_\mu^a(x) h^{-1}(x) + h(x)\partial_\mu h^{-1}(x)  
\end{equation}
then the resulting moduli space \ $\mathcal{A}/\mathcal{G}$ \ is a point. 
This is also true for the Abelian theory (Maxwell theory/classical eletrodynamics). 
To conclude, there is no flexibility in incorporating and describing a phase transition in this context. 
This can also be seen as a result of  the scale invariance of the classical pure Yang-Mills action (32)
which does not allow the possibility of symmetry breaking. \\

To enforce spontaneous symmety breaking, in a relatively simple context,  
one has to incorporate scalar fields in the theory.  If ones   follows the steps of the global symmetry 
breaking case and minimally couple the Yang-Mills field to a (complex) scalar field \ $\phi$,  \ one gets the action 
\begin{equation}
        \mathcal{S}[\phi, A] = \int_\mathcal{M} \left\{   -\frac{1}{4g^2} \mathrm{Tr}(F_{\mu\nu}^a F^{\mu\nu a}) + 
                              \mathrm{Tr}(\mathcal{D}_\mu \phi)^\dagger (\mathcal{D}^\mu \phi) - V(\phi, \phi^\dagger) \right\} \mathrm{dvol}_\mathcal{M}
\end{equation}    
Here we still use the conventions of (32)-(36) and we have in addition for the scalar field the covariant derivative
\begin{equation}
      \mathcal{D}_\mu \phi = \partial_\mu \phi  -  ig \mathcal{T}^a A^a_\mu \phi
\end{equation}
where the dagger stands for the Hermitian conjugation of the complex scalar field.  
It should be noticed  that \ $A^a_\mu$ \ and \ $\phi$ \ do not have to belong to the same representation of
 the Lie group \ $\mathbb{G}$. \ We  most conventionally place \ $A^a_\mu$ \ in the adjoint representation of \ $\mathbb{G}$ \  
whereas  we place \ $\phi$ \ in the fundamental representation of \ $\mathbb{G}$ \ following the example of the 
Standard Model of Particle Physics. However any other set of representations can be equally well accommodated by the formalism.\\
 
 The overall space is the tensor product 
of a principal fiber bundle  with typical fiber \  $\mathbb{G}$ \ expressing the gauge degrees of freedom as in 
the case of pure Yang-Mills theory,  with the scalar/Higgs field being 
described by an associated fiber bundle having a typical fiber the particular representation 
(usually the fundamental) of \ $\mathbb{G}$. \ 
As in the case of pure scalar fields (1), there is no need to know the exact form of the potential energy 
  \ $V(\phi, \phi^\dagger)$ \ for our purposes \\

The field equations which are resulting from the variation of (40) with respect to the gauge and the scalar/Higgs fields are 
 \begin{equation} 
    (D_\mu F^{\mu\nu }) ^ a \  = \ ig \left\{ \phi^\dagger  T^a  (\mathcal{D}^\nu \phi)  - (\mathcal{D}^\nu \phi)^\dagger  T^a \phi \right\}
 \end{equation}    
and 
\begin{equation}
         (\mathcal{D}^\mu \mathcal{D}_\mu \phi)_\alpha \ = \ - \frac{\partial V(\phi, \phi^\dagger)}{\partial \phi^\alpha}
\end{equation}
Following the lead of (1), (2) for scalar fields alone, in the case of the Yang-Mills-Higgs system, 
it is assumed that the classical vacuum is chosen based on the condition 
\begin{equation}
V(\phi, \phi^\dagger) = 0
\end{equation}  
One way to satisfy the Yang-Mills-Higgs equations (42), (43) given (44) is to use the flat 
connections of the pure Yang-Mills theory (37)  alongside a parallel (covariantly constant) Higgs section
\begin{equation}
       \mathcal{D}_\mu \phi = 0
\end{equation}
We see that (43) is not the equation of a harmonic map as it uses the covariant derivative \ 
$\mathcal{D}_\mu$ \   on the associated bundle related to \ $\phi$ \ rather than a ``usual"/coordinate derivative. 
So, even if one linearizes the Higgs scalar \ $\phi$ \ around a particular point of the vacuum, which is
determined by  (37), (45), one still cannot obtain \ $\phi$ \  as expressed through a disjoint set of  harmonic functions, in general. 
This happens because one can no longer ignore the coupling of \ $\phi$ \  to the gauge potential \ $A^a_\mu$ \ which introduces an additional
``flexibility"/posibilities in the covariant derivative, thus invalidating the rigidity of the equations required to obrtain harmonic functions. \\

On the other hand, if we use quasi-static fields, therefore we ignore the time variations of the fields on Minkowski space-time, and
if we also assume that we have gauge fields with zero curvature (37), then indeed the Yang-Mills-Higgs system, essentially through (43),
can be approximated by a set of harmonic functions, which are the coordinate functions of the Higgs field $\phi$. \  
And this would give rise to a form of the geodesic rule for local/gauge defects.\\
 
The issue that remains to be resolved  is not whether it is theoretically possible to formulate the geodesic rule for local/gauge defect 
formation;  this is certainly possible as argued  here. This happens because to reach this conclusion we have not used any specific 
parametrizations but have relied on purely geometric and analytic arguments. 
So the formulation of the geodesic rule is possible, but is it physical? Is this what we observe in the formation of local/gauge defects?\\

These questions are related to whether the above quite strong assumptions on the Yang-Mills and the Higgs fields 
are correctly describing the experimental data. Moreover it may be worth wondering if they are compatible with results of simulations. 
If discrepancies arise then one may examine what are the underlying reasons. We believe that this issue 
is unclear and needs further investigation. What do not address in this work how this picture may be modified in 
the case of the Yang-Mills-Higgs system at non-zero temperature, 
somethng which should be relevant in addressing the above questions. \\


\section{Discussion and conclusions}

In this work we presented an argument about the validity of the geodesic rule for global topological defects based on the mean value property 
of harmonic functions. We also argued about its validity, within the stated approximations, for the case of a classical  field theory 
in non-zero temeprature. We pointed out why this geodesic rule cannot be firmly established using the present approach for the case of 
local/gauge defects, even though it might still be valid in some particular cases.\\

In essence the present work is a  continuation of \cite{NK1, NK2, NK3} \ with a view toward gauge/local defects. It uses of the ``rigidity" of 
harmonic functions, a ``rigidity" which is  be seen  thorugh  the  maximum principle or the  Harnack inequality, to argue for the validity of the 
geodesic rule.  But this rigidity is not sufficient to allow someone to draw wide-ranging conclusions about the case of local/gauge defects. 
Therefore one cannot make any general claims regarding the validity of the geodesic rule for local/gauge defect formation based on the current approach. \\

It is probably uncontested  that whether the geodesic rule per se is valid  or not, and if not then what replaces it, or if such a general rule even exists, 
is  imporant in  understanding topological defect formation in first-order phase transitions. 
Tackling this problem, we are faced with multiple theoretical challenges from understanding 
bubble nucleation and evolution in thermal field theories to describing the bubble collisions in a first-order, even in quasi-equilibrium, phase transition. 
A related set of questions are about the typical size, shape (open or closed/loops, for the case of strings) and density of the defects 
which are formed in such a phase transition. We address in this work some of the above points, but admittedly the most questions are  
not answered through the current approach.\\
     
A more flexible path instead of trying to derive the geodesic rule, which seems to be better suited to field theories in non-zero temperature, 
and probably to the Yang-Mills-Higgs system,  is to use optimal transportation as was done for the case of global defect formation for finite-temperature 
field theories in the present work. Even in the case of quasi-static configurations, which are assumed in order for   the edifice of 
Statistical Mechanics and Thermodynamics to be applicalle, and without resorting to more ``exotic" forms of the partition functions/path integrals 
(15) by using power-law expressions of the action rather than exponential ones to account for non-Markovian collective properties and non-Gaussian 
(even L\'{e}vy) distributions, we believe that the use of optimal transportation in smooth metric-measure spaces in lieu of the vacuum 
manifold \ $(\mathbb{M}, \mathbf{g})$ \ in the global case,  may provide a path toward, and some non-trivial results, when the current approach is 
not applicable.\\ 
         

\end{document}